\documentclass[11pt,a4paper]{article}
\usepackage[margin=25mm,top=23mm,bottom=24mm]{geometry}
\usepackage{amsmath,amssymb,graphicx,booktabs,array}
\usepackage[numbers,sort&compress]{natbib}
\usepackage{xcolor}
\definecolor{paperlink}{HTML}{21516E}
\usepackage[colorlinks=true,allcolors=paperlink,breaklinks=true]{hyperref}
\hypersetup{pdftitle={Essential Singularities in Complex Entropy Functionals and the Reconstruction of Gravitational Dynamics},pdfauthor={Wen-Xiang Chen}}
\newcommand{\doi}[1]{doi: \href{https://doi.org/#1}{\nolinkurl{#1}}}
\numberwithin{equation}{section}
\allowdisplaybreaks[2]
\title{\bfseries Essential Singularities in Complex Entropy Functionals and the Reconstruction of Gravitational Dynamics}
\author{Wen-Xiang Chen\\[3pt]
\small School of Electronic Information, Guangzhou City University of Technology,\\
\small Guangzhou, China\\
\small\href{mailto:wxchen4277@qq.com}{wxchen4277@qq.com}}
\date{}
\begin{document}
\maketitle
\begin{abstract}
Can a complex entropy functional recover gravitational field equations that are underdetermined by horizon data? For \(Z=\exp(C+iA/B)\) on a real space of fields, exact stationarity requires both \(\delta C=0\) and \(B\delta A-A\delta B=0\). If \(A/B\) has a pole in a complex parameter and \(C\) is holomorphic there, both \(e^{A/B}\) and \(e^{C+iA/B}\) have an essential singularity. We derive the consequences for three gravitational constructions. A normalized residue in an external regulator recovers the prescribed null-vector entropy functional exactly. Requiring its stationarity in every null direction gives the Einstein equation, with the cosmological constant as an integration constant. Einstein gravity and quadratic metric gravity nevertheless admit the same singularity class while differing by a scalar curvature mode. A spherical family sharpens the obstruction. Its horizon area, surface gravity, propagation residue and asymptotic mass are independent of the deformation, yet an angular null projection of the Ricci tensor detects it. In areal radius, the first regular Laurent coefficient recovers the deformation within this family. Finally, the coalescing horizons of a charged black hole produce an essential factor in a test-wave phase alongside a logarithmic branch.
\end{abstract}
\noindent\textbf{Keywords}\quad black-hole thermodynamics, essential singularity, null-vector variation, horizon residue, Einstein equation, extremal horizon

\section{Introduction}
The area of a stationary black hole enters both its mechanical first law and its entropy \cite{bardeen1973,bekenstein1973,hawking1975,wald2001}. One can ask the inverse question. How much of the gravitational field equation follows from a thermodynamic prescription? The answer depends on which data can be varied. The radial field equation on a spherical horizon can take the form of a first law, including a pressure term. This correspondence extends to the spherical sector of Lanczos--Lovelock gravity when the appropriate entropy is supplied \cite{padmanabhan2002,paranjape2006}. A first-law identity evaluated at one radius samples a particular projection of the field equation.

A stronger inference becomes possible when the thermodynamic input applies to a sufficiently rich set of local probes. Jacobson imposed a Clausius relation on every local acceleration horizon with a specified area entropy \cite{jacobson1995}. Padmanabhan and Paranjape varied a prescribed functional of an auxiliary null vector while keeping the metric fixed \cite{padmanabhan2007null,padmanabhan2010}. Changing the entropy density in a local-horizon argument affects the balance law or its integrability conditions \cite{eling2006,guedens2012,dey2016}. Entanglement equilibrium in small balls uses still different information, including a reference vacuum, a constrained volume variation and a first-order expansion \cite{jacobson2016,bueno2017}. A comparison of these constructions calls for specifying the physical variations as carefully as the entropy itself.

In an earlier analysis, Chen compared the all-null variational principle with the residue of the radial propagation differential at a simple horizon \cite{chen2026}. The same preprint gave spherical metrics with equal horizon residue, area, surface gravity and mass, but unequal vacuum curvature residuals. The present question concerns an extension of that proposal. Suppose one replaces an entropy exponential by \(\exp(C+iA/B)\), so that exponentiating a pole produces infinitely many negative Laurent coefficients. Can these coefficients supply the bulk information missing from the original data?

Two tests make the question precise. First, one can fix the phase functional, vary its fields, and identify which terms in its variation generate curvature. Second, one can hold the proposed horizon data fixed and evaluate a component of the bulk field equation that those data would have to determine. We apply both tests and compare the regulator singularity with the radial phase of a massless wave. Throughout, recovery of the Einstein equation means recovery of \(G_{ab}+\Lambda g_{ab}=8\pi G T_{ab}\) pointwise on a region, with a prescribed conserved source. A particular evolution also requires matter dynamics and appropriate initial or boundary conditions.

\paragraph{Conventions.}
The spacetime dimension is four, the metric signature is \((-+++)\), and \(c=\hbar=k_{\mathrm B}=1\). We retain Newton's constant \(G\). The connection is Levi--Civita and our signs obey
\begin{equation}
 [\nabla_c,\nabla_d]v^a=R^a{}_{bcd}v^b,\qquad
 R_{bd}=R^a{}_{bad},\qquad G_{ab}=R_{ab}-\tfrac12 Rg_{ab}.
\end{equation}
All bulk variations have compact support in the interior of the integration region. Smooth real fields suffice for the variational identities. We assume a holomorphic continuation only where a local complex coordinate or contour is introduced. The labels \(A\) and \(B\) in the exponent carry no prior identification with area or temperature.

\section{What the singularity records}
\label{sec:analytic}

Let \(q\) denote the fields, let \(A[q],B[q],C[q]\) be scalar functionals, and put
\begin{equation}
 K[q]=\frac{A[q]}{B[q]},\qquad Z[q]=\exp\!\left(C[q]+iK[q]\right).
 \label{eq:ansatz}
\end{equation}
Both terms of the exponent are dimensionless. Until a complex variable and its domain are specified, \(Z[q]\) at a chosen field configuration is just a number. We use two complex variables for different purposes. The dimensionless regulator \(\epsilon\) enters through \(B=\epsilon\) and stays fixed during field variation. The length coordinate \(z=r-r_h\) describes a local analytic continuation in areal radius at fixed geometry. Identifying \(\epsilon\) with \(z/\ell\) for a length \(\ell\) would require a prescription for how the contour and the horizon move under a variation. No such identification enters our results.

\subsection{A pole of the exponent}

Consider a meromorphic function \(K(z)\) with a pole of order \(m\geq1\) at zero. Its principal part starts with \(a_{-m}z^{-m}\), \(a_{-m}\ne0\). Let \(C(z)\) be holomorphic at zero. Write \(H=uK+C\), where \(u\ne0\) is constant, and \(Y=e^H\). Differentiation gives
\begin{equation}
 \frac{Y'}{Y}=H'=-mu a_{-m}z^{-m-1}+O(z^{-m}).
 \label{eq:ord}
\end{equation}
If \(Y\) extended meromorphically through zero, it would have the form \(Y=z^d h(z)\) there, with an integer \(d\), \(h\) holomorphic and \(h(0)\ne0\). This factorization would give
\begin{equation}
 \frac{Y'}{Y}=\frac{d}{z}+\frac{h'}{h}.
\end{equation}
The right-hand side has at most a simple pole, whereas Eq.~\eqref{eq:ord} has order \(m+1\). Thus the singularity of \(Y\) is essential. Both \(e^{K}\) and \(e^{C+iK}\) obey this argument. If \(C\) has its own principal part, the combined exponent must be examined first. For example \(C=-uK\) gives \(Y=1\). These are local statements about holomorphic functions on a punctured disk \cite{conway1978,stein2003}.

For \(K=a/z\), \(a\ne0\), and \(C=C_0\), the exponential series directly gives
\begin{equation}
 e^{C_0+ua/z}=e^{C_0}\sum_{n=0}^\infty
             \frac{(ua)^n}{n!}z^{-n}.
 \label{eq:series}
\end{equation}
If \(z\) is a length then \(a\) must be a length. Once \(a\), \(u\), and \(C_0\) are fixed, even the infinitely many nonzero principal coefficients contain no further adjustable parameters. A logarithm leads to different analytic behavior. On a branch with \(\ell>0\) and \(s\) holomorphic,
\begin{equation}
 \exp[-p\log(z/\ell)+s(z)]=(z/\ell)^{-p}e^{s(z)} .
 \label{eq:logbranch}
\end{equation}
A positive integer \(p\) gives a pole of order \(p\). One positive circuit multiplies the branch by \(e^{-2\pi i p}\), which is unequal to one for \(p\notin\mathbb Z\).

\subsection{Residue, amplitude and winding}

Orient a small circle \(\gamma_\rho:|z|=\rho\) counterclockwise. For a Laurent series \(Y(z)=\sum_{j\in\mathbb Z} b_jz^j\), substitute \(z=\rho e^{i\theta}\) into its contour integral. A monomial contributes
\begin{equation}
 \frac{1}{2\pi i}\oint_{\gamma_\rho}z^j\,dz
 =\frac{\rho^{j+1}}{2\pi}\int_0^{2\pi}e^{i(j+1)\theta}\,d\theta
 =\begin{cases}1,&j=-1,\\0,&j\ne-1.\end{cases}
 \label{eq:filter}
\end{equation}
Uniform convergence on the circle permits termwise integration
\cite{stein2003}. For Eq.~\eqref{eq:series} with \(u=i\), this gives
\(\operatorname{Res}_0(Y\,dz)=ia e^{C_0}\). A constant shift of the amplitude exponent rescales the residue. Any physical charge assigned to it would need a normalization.

To see how the regular part of the exponent enters, expand \(e^{C(z)}=\sum_{k\geq0} c_kz^k\). Choose a circle inside its disk of convergence. Multiplying this series by \(e^{ia/z}\) gives terms \(c_k(ia)^n z^{k-n}/n!\). Their absolute sum on the circle is bounded by \(\big(\sum_{k\geq0}|c_k|\rho^k\big)e^{|a|/\rho}\); hence the two sums may be integrated in either order. Eq.~\eqref{eq:filter} selects \(n=k+1\):
\begin{equation}
 \operatorname{Res}_0(e^{C(z)+ia/z}\,dz)
 =\sum_{k=0}^\infty c_k\,\frac{(ia)^{k+1}}{(k+1)!}.
 \label{eq:mix}
\end{equation}
The logarithmic derivative measures a different quantity. Here the exponent is single-valued on the circle, so
\begin{equation}
 \frac{dY}{Y}=\left(C'(z)-\frac{ia}{z^2}\right)dz,\qquad
 \frac{1}{2\pi i}\oint_{\gamma_\rho}\frac{dY}{Y}=0 .
 \label{eq:wind}
\end{equation}
This last integral is the winding number of the image of the circle about zero. Its vanishing follows from the single-valued primitive \(C+i a/z\) even though \(Y\) is essential at the puncture. A factor \(z^d\) with integer \(d\) would instead add \(d\,dz/z\) and shift the winding by \(d\).

\section{Exact stationarity and the choice of variational operator}
\label{sec:variation}

\subsection{Which variations survive exponentiation?}

Consider a differentiable real path \(q(t)\) through a physical configuration with \(B\ne0\), and write \(\delta=d/dt|_{t=0}\). On the physical domain \(C\) and \(K\) are real. Differentiating first \(1/B\), then \(A/B\), and finally \(Z\), gives
\begin{align}
 \delta(B^{-1})&=-B^{-2}\delta B,\\
 \delta K&=B^{-1}\delta A-AB^{-2}\delta B,\nonumber\\
 \delta Z&=Z\,[\,\delta C+i(B^{-1}\delta A-AB^{-2}\delta B)\,].
 \label{eq:var}
\end{align}
Because \(Z\ne0\) at finite exponent, exact stationarity in all admissible directions is equivalent to the two real conditions
\begin{equation}
 \delta C=0,\qquad B\,\delta A-A\,\delta B=0
 \quad\text{for every admissible variation.}
 \label{eq:realvar}
\end{equation}
In contrast, complex conjugation on this real domain gives
\begin{equation}
 |Z|^2=e^{C+iK}e^{C-iK}=e^{2C},\qquad
 \delta |Z|^2=2e^{2C}\delta C.
 \label{eq:modulus}
\end{equation}
A squared modulus carries no phase in this construction. Calling it a probability would require a measure and normalization. If either exponent is complex on the physical domain, Eq.~\eqref{eq:var} still holds, but the separation in Eq.~\eqref{eq:realvar} must be redone.

For a field-independent \(B=\epsilon\ne0\) and constant \(C_0\), the multiplier of \(\delta A\) in \(\delta Z\) is \(iZ/\epsilon\). Replacing \(i\) by 1 changes that multiplier to \(Z/\epsilon\), which is also nonzero. Both exponentials have exactly the stationary configurations of \(A\). For the complex exponential on the real physical domain, allowing \(C\) to vary restricts the solution to the common stationary configurations of \(A\) and \(C\). This intersection can be empty. For the real variable \(q\), take \(A=q^2/2,\ C=q,\ B=\epsilon\in\mathbb R\setminus\{0\}\). The phase requires \(q=0\), while \(dC/dq=1\) everywhere. This \(Z\) has no real stationary point.

For a field-dependent global denominator, Eq.~\eqref{eq:var} gives for each component
\begin{equation}
 \frac{\delta K}{\delta q^I(x)}
 =\frac1B\frac{\delta A}{\delta q^I(x)}
   -\frac A{B^2}\frac{\delta B}{\delta q^I(x)} .
 \label{eq:nonlocal}
\end{equation}
The two prefactors are numbers at a specified field configuration. If one integrates a local ratio \(a(x)/b(x)\) instead, the weights \(1/b(x)\) and \(a(x)/b(x)^2\) stay inside the integral and are themselves differentiated in integrations by parts. Changing the definition changes the variational problem.

Exact stationarity of \(Z[q]\) also differs from stationary phase in an integral. For instance, away from the critical points of a real phase \(A(x)\), a smooth compactly supported amplitude \(u(x)\) obeys
\begin{equation}
 \int u(x)e^{iA(x)/\epsilon}\,dx
 =-\frac{\epsilon}{i}\int
       \frac{d}{dx}\!\left(\frac{u(x)}{A'(x)}\right)
       e^{iA(x)/\epsilon}\,dx ,
 \quad \inf_{\operatorname{supp}u}|A'|>0 .
\end{equation}
This follows by differentiating the exponential and integrating by parts once. It explains suppression of nonstationary regions as real \(\epsilon\to0\), provided the amplitude and phase are fixed and regular \cite{olver1974}. The gravitational construction below uses finite \(\epsilon\) and requires no integration over fields.

\subsection{A derivative-square phase}

Consider the local functional of an auxiliary vector \(n^a\), with metric fixed,
\begin{equation}
 S_0[n]=\frac{1}{8\pi G}\int_V dV_g\,(\nabla_a n_b)(\nabla^a n^b),
 \qquad dV_g=\sqrt{-g}\,d^4x.
\end{equation}
Metric compatibility and the fixed connection make the two terms obtained by variation equal. Applying the product rule to one factor yields
\begin{align}
 \delta S_0
 &=\frac1{4\pi G}\int_V dV_g\,(\nabla^a n_b)\nabla_a\delta n^b
 \nonumber\\
 &=\frac1{4\pi G}\int_V dV_g\,
 \left[\nabla_a\big((\nabla^a n_b)\delta n^b\big)
       -(\Box n_b)\delta n^b\right],\qquad \Box=\nabla_a\nabla^a .
\end{align}
For compactly supported variations the divergence has zero integral. Adding \(\int_V dV_g\,\lambda g_{ab}n^a n^b\) and varying \(n^b,\lambda\) independently gives
\begin{equation}
 -\frac{1}{4\pi G}\Box n_b+2\lambda n_b=0,\qquad n^a n_a=0 .
 \label{eq:bare}
\end{equation}
These equations still involve second derivatives of the auxiliary field. Its null norm does not imply the Killing equation. In Cartesian Minkowski coordinates, choose \(n^a=(1,\cos(kx),\sin(kx),0)\) with \(k\ne0\). This field is null everywhere. Differentiating twice gives
\begin{equation}
 \Box n^a=(0,-k^2\cos(kx),-k^2\sin(kx),0).
 \label{eq:flatnull}
\end{equation} The time component of Eq.~\eqref{eq:bare} forces \(\lambda=0\), while its spatial components would require both the sine and cosine to vanish. Thus even a flat vacuum geometry fails the all-null test built from \(S_0\). The antisymmetric contraction examined next changes precisely this step.

\section{Which phase gives the Einstein equation?}
\label{n:sec}

\subsection{The constrained functional}

Let \(V\) be a spacetime region with oriented boundary. Fix the metric and a
symmetric, conserved stress tensor on \(V\). The fields to be varied are a real
auxiliary vector \(n^a\) and a real scalar multiplier \(\lambda\).
Write \(dV_g=\sqrt{-g}\,d^4x\). The Einstein member of the null-vector
entropy principle of Padmanabhan and Paranjape
\cite{padmanabhan2007null} uses the tensor
\begin{equation}
 P_{ab}{}^{cd}
 =\frac{1}{32\pi G}
  \big(\delta_a^c\delta_b^d-\delta_a^d\delta_b^c\big),
 \qquad \nabla_e P_{ab}{}^{cd}=0 .
 \label{n:p}
\end{equation}
The second identity follows from covariant constancy of the identity tensor.
With the following overall sign convention, the constrained functional and
its exponential are
\begin{align}
 S_\lambda[n;g,T]
 &=\int_V dV_g\,
 \left(4P_{ab}{}^{cd}\nabla_c n^a\nabla_d n^b
       -T_{ab}n^a n^b+\lambda g_{ab}n^a n^b\right),
 \label{n:action}\\
 Z_\epsilon &=\exp(C_0+i S_\lambda/\epsilon).
 \label{n:Z}
\end{align}
Here \(C_0\) is constant and the external dimensionless parameter
\(\epsilon\) is held fixed at a nonzero value. With \(n^a\) dimensionless
in an orthonormal frame, the derivative term scales as
\(G^{-1}L^{-2}=L^{-4}\); the stress and multiplier have the same
dimensions. Integration over the four-volume gives a dimensionless phase.
At finite \(\epsilon\), direct differentiation gives
\begin{equation}
 \delta Z_\epsilon=\frac{i}{\epsilon}Z_\epsilon\,\delta S_\lambda .
 \label{n:fixreg}
\end{equation}
The prefactor is nonzero. A physical oscillatory phase uses real
\(\epsilon\); the stationary-set identity in Eq.~\eqref{n:fixreg} also
holds at any fixed nonzero complex \(\epsilon\). The latter extension lets
us take a contour integral after specifying the field dependence.

\subsection{Direct variation and a check from the boundary current}

Put \(D=\nabla_a n^a\). Contracting the two Kronecker-delta products in
Eq.~\eqref{n:p} separately gives
\begin{equation}
 4P_{ab}{}^{cd}\nabla_c n^a\nabla_d n^b
 =\frac{1}{8\pi G}
  \left[D^2-(\nabla_a n^b)(\nabla_b n^a)\right].
 \label{n:contract}
\end{equation}
For the derivative part \(S_{\rm der}\), the metric and connection are
fixed. Both factors in the second product make the same contribution
after interchanging the dummy indices \(a,b\). Thus
\begin{align}
 \delta S_{\rm der}
 &=\frac{1}{4\pi G}\int_V dV_g
  \left(D\nabla_b\delta n^b
       -(\nabla_b n^a)\nabla_a\delta n^b\right) \nonumber\\
 &=\frac{1}{4\pi G}\int_V dV_g\,\delta n^b
   \left(\nabla_a\nabla_b n^a-\nabla_b\nabla_a n^a\right)
 =\frac{1}{4\pi G}\int_V dV_g\,R_{cb}n^c\delta n^b .
 \label{n:direct}
\end{align}
The integration by parts uses compact support of the variations in the
interior. For the last equality our curvature convention gives
\([\nabla_a,\nabla_b]n^a=R^a{}_{cab}n^c=R_{cb}n^c\).
The matter term varies as \(-2T_{bc}n^c\delta n^b\). Varying the multiplier
term supplies \(2\lambda n_b\delta n^b+(n^a n_a)\delta\lambda\). With
\(E_{ab}=R_{ab}/(8\pi G)-T_{ab}\), their sum is
\begin{equation}
 \delta S_\lambda=
 \int_V dV_g\,
 \left[2(E_{bc}+\lambda g_{bc})n^c\delta n^b
       +(n^a n_a)\delta\lambda\right].
 \label{n:delta}
\end{equation}
The independent test fields \(\delta n^b,\delta\lambda\) are unrestricted
in the multiplier formulation. The fundamental lemma of the calculus
of variations gives the two local equations
\begin{equation}
 (E_{bc}+\lambda g_{bc})n^c=0,\qquad n^a n_a=0 .
 \label{n:el}
\end{equation}

A second derivation exposes the surface term lost in the integration by
parts. Define \(J^a=n^a D-n^b\nabla_b n^a\). The product rule yields
\begin{align}
 \nabla_a J^a
 &=D^2-(\nabla_a n^b)(\nabla_b n^a)
     +n^b\big(\nabla_b\nabla_a n^a-\nabla_a\nabla_b n^a\big)
       \nonumber\\
 &=D^2-(\nabla_a n^b)(\nabla_b n^a)-R_{ab}n^a n^b .
 \label{n:current}
\end{align}
Substituting the rearranged identity into Eq.~\eqref{n:action} and applying
the divergence theorem gives
\begin{equation}
 S_\lambda=
 \frac{1}{8\pi G}\int_{\partial V} J^a\,d\Sigma_a
 +\int_V dV_g\,(E_{ab}+\lambda g_{ab})n^a n^b .
 \label{n:boundary}
\end{equation}
Here \(d\Sigma_a\) is the directed surface element. Compact support ensures
that \(\delta n\) and its derivatives vanish near \(\partial V\).
The variation of the flux therefore vanishes even when the flux itself
is finite and nonzero. The remaining algebraic variation reproduces
Eq.~\eqref{n:delta}, including the sign of the Ricci term.

\subsection{From all null directions to a tensor equation}

For one stationary field, contracting Eq.~\eqref{n:el} with \(n^b\)
eliminates \(\lambda\) and samples one null projection. The physical
postulate imposes stationarity for every smooth local null field, allowing
its multiplier to be chosen for that field. Any nonzero null vector at a
point extends locally by holding its components fixed in a smooth
orthonormal frame. Consequently, at each point,
\begin{equation}
 X_{ab}k^a k^b=0\quad\text{for every null } k^a,
 \qquad X_{ab}=R_{ab}-8\pi G T_{ab}.
 \label{n:allnull}
\end{equation}
To see exactly what this determines, take \(k^{\hat a}=(1,\boldsymbol u)\)
in a frame of signature \((-+++)\), with \(|\boldsymbol u|=1\). Symmetry
of \(X\) gives
\begin{equation}
 f(\boldsymbol u)=X_{\hat0\hat0}
 +2X_{\hat0\hat i}u^i+X_{\hat i\hat j}u^i u^j=0 .
 \label{n:poly}
\end{equation}
For each spatial basis vector \(\boldsymbol e_i\), subtracting
\(f(-\boldsymbol e_i)\) from \(f(\boldsymbol e_i)\) gives
\(4X_{\hat0\hat i}=0\). Adding the same two equations gives
\(X_{\hat i\hat i}=-X_{\hat0\hat0}\) (no sum).
For \(i\ne j\), insert \((\boldsymbol e_i+\boldsymbol e_j)/\sqrt{2}\).
The diagonal terms cancel \(X_{\hat0\hat0}\), leaving
\(X_{\hat i\hat j}=0\). These component equations amount to
\begin{equation}
 X_{ab}=\phi g_{ab},\qquad
 \phi=\tfrac14 g^{ab}X_{ab}.
 \label{n:puretrace}
\end{equation}
The scalar is smooth wherever \(X\) and the metric are smooth.
Metric compatibility, the contracted Bianchi identity, and prescribed
stress conservation now give, in this order,
\begin{align}
 \nabla_b\phi
 &=\nabla^a(\phi g_{ab})
 =\nabla^aR_{ab}-8\pi G\nabla^aT_{ab}
 =\tfrac12\nabla_b R,\nonumber\\
 \nabla_b(\tfrac12R-\phi)&=0,\qquad
 \phi=\tfrac12R-\Lambda ,
 \label{n:Bianchi}
\end{align}
where \(\Lambda\) is constant on each connected component. Substitution
into Eq.~\eqref{n:puretrace} gives
\begin{equation}
 G_{ab}+\Lambda g_{ab}=8\pi G T_{ab}.
 \label{n:Einstein}
\end{equation}
Conversely, Eq.~\eqref{n:Einstein} implies
\(E_{ab}=(R/2-\Lambda)g_{ab}/(8\pi G)\). Choosing
\(\lambda=-(R/2-\Lambda)/(8\pi G)\) solves Eq.~\eqref{n:el}
for each null field. This converse establishes equivalence with the local
field equation under the all-directions postulate. Its physical inputs include
the particular tensor in Eq.~\eqref{n:p}, the relative normalization of
the matter term, and conservation of \(T_{ab}\). Jacobson's local
horizon construction supplies its own inputs through heat flux and the
Clausius relation \cite{jacobson1995}; other tensor choices in the
null-vector construction can encode higher-curvature dynamics in suitable
dimensions \cite{lovelock1971,padmanabhan2007null}. Equation~\eqref{n:Einstein}
allows Weyl curvature in vacuum, and specifying a spacetime solution still
requires appropriate initial or boundary data.

\subsection{Regulator residue and the on-shell value}

At a fixed field configuration, write \(s=S_\lambda[n;g,T]\). On
the positively oriented circle \(|\epsilon|=\rho>0\) the series
\begin{equation}
 Z_\epsilon=e^{C_0}\sum_{j=0}^\infty
        \frac{(is)^j}{j!}\epsilon^{-j}
 \label{n:exp}
\end{equation}
converges absolutely and uniformly, since the absolute sum is bounded
by \(|e^{C_0}|e^{|s|/\rho}\). Only \(j=1\) contributes to the
contour integral. Hence
\begin{align}
 \mathcal R
 &=\frac{1}{2\pi i}\oint_{|\epsilon|=\rho}
                  Z_\epsilon\,d\epsilon
 =i e^{C_0} S_\lambda,\qquad
 S_\lambda=\frac{e^{-C_0}}{i}\mathcal R ,
 \label{n:res}\\
 \delta\mathcal R&=i e^{C_0}\,\delta S_\lambda .
 \label{n:resvar}
\end{align}
For a \(C^1\) family parameterized by real \(t\), the differentiated
integrand is bounded on the circle by
\(|e^{C_0}|e^{|s(t)|/\rho}|s'(t)|/\rho\), uniformly on a compact
interval of \(t\). This also justifies differentiating under the
integral. If the amplitude exponent is a field-dependent \(C[q]\)
independent of \(\epsilon\), the same calculation with phase \(A[q]\)
gives \(\mathcal R=i e^C A\) and
\(\delta\mathcal R=i e^C(\delta A + A\delta C)\).
Recovering \(A\) then requires the field-dependent factor \(e^{-C}/i\);
varying the unnormalized residue imposes a different condition in general.

On an Einstein solution with null \(n\), the bulk integrand of
Eq.~\eqref{n:boundary} vanishes. Thus \(s\) equals the boundary flux
divided by \(8\pi G\). A vanishing flux gives \(Z_\epsilon=e^{C_0}\),
with a removable singularity at \(\epsilon=0\). A nonzero flux gives
infinitely many nonzero negative Laurent coefficients in Eq.~\eqref{n:exp}
and an essential singularity there. Both cases obey Eq.~\eqref{n:Einstein}.
Even at \(s=0\), the derivative for a general off-shell deformation must
be evaluated using Eq.~\eqref{n:fixreg} before imposing stationarity.
A numerical interpretation of the boundary flux as black-hole entropy
requires a horizon prescription and its normalization, as illustrated by
the distinct Noether-charge construction for stationary horizons
\cite{wald1993,iyer1994}.

\section{Two metric actions with the same regulator singularity}
\label{a:actions}

The action provides a direct test of how much information the singularity class
retains. Hold the matter fields $\Psi$ fixed during metric variation and take
\begin{equation}
 I_f[g,\Psi]=\frac{1}{16\pi G}\int_V \sqrt{-g}\,f(R)\,d^4x
                 + I_{\mathrm m}[g,\Psi],
 \qquad
 f(R)=R-2\Lambda_0+bR^2,\qquad b=\alpha\ell^2 .
 \label{a:action}
\end{equation}
Here $\ell$ is a length, $\alpha$ is dimensionless and $[\Lambda_0]=L^{-2}$.
Every term in $f$ has dimension $L^{-2}$ and $I_f$ is dimensionless.
The choice $b=0$ gives the Einstein--Hilbert action. In both actions
$\Lambda_0$ is prescribed before variation. In the null-vector construction
the corresponding constant is determined by integration.

\subsection{Metric variation and trace}
\label{a:trace-section}

Let $u^{ab}=\delta g^{ab}$, $u_{ab}=g_{ac}g_{bd}u^{cd}$ and
$u=g_{ab}u^{ab}$. Varying $g_{ac}g^{cb}=\delta_a^b$ and using the determinant
identity $\delta\log|g|=g^{ab}\delta g_{ab}$ gives
\begin{equation}
 \delta g_{ab}=-u_{ab},\qquad
 \delta\sqrt{-g}=-\tfrac12\sqrt{-g}\,u .
 \label{a:det}
\end{equation}
The Levi--Civita connection varies with the metric. Its variation and the
Palatini identity for the Ricci tensor read
\begin{align}
 \delta\Gamma^c{}_{ab}
   &=-\tfrac12\bigl(\nabla_a u^c{}_b+\nabla_b u^c{}_a-\nabla^c u_{ab}\bigr),
   \label{a:christoffel}\\
 \delta R_{ab}
   &=\nabla_c\delta\Gamma^c{}_{ab}-\nabla_b\delta\Gamma^c{}_{ac}.
   \label{a:palatini}
\end{align}
Contracting the first identity gives
$g^{ab}\delta\Gamma^c{}_{ab}=-\nabla_a u^{ac}+\tfrac12\nabla^c u$
and $\delta\Gamma^c{}_{ac}=-\tfrac12\nabla_a u$. Thus the second yields
\begin{equation}
 \delta R=R_{ab}u^{ab}+g^{ab}\delta R_{ab}
         =R_{ab}u^{ab}+\Box u-\nabla_a\nabla_b u^{ab},
 \qquad \Box=\nabla_a\nabla^a .
 \label{a:deltaR}
\end{equation}
The order of the two dummy differentiated indices can be interchanged in this
fully contracted expression by the symmetry of $u^{ab}$.

Write $F_R=df/dR$ and $dV_g=\sqrt{-g}\,d^4x$. The metric perturbation has
compact support in the interior of $V$, so all surface integrals in the
following integrations by parts vanish.
\begin{align}
 \int_V F_R\Box u\,dV_g
    &=-\int_V (\nabla_a F_R)\nabla^a u\,dV_g
      =\int_V u\Box F_R\,dV_g,\label{a:ibp1}\\
 -\int_V F_R\nabla_a\nabla_b u^{ab}\,dV_g
    &=\int_V (\nabla_a F_R)\nabla_b u^{ab}\,dV_g
      =-\int_V u^{ab}\nabla_b\nabla_a F_R\,dV_g .
      \label{a:ibp2}
\end{align}
This assumption suffices for the bulk equations. A variational principle
that permits perturbations up to a finite boundary requires a choice of
boundary terms and boundary data, particularly when $b\ne0$
\cite{dyer2009,sotiriou2010}. Using the scalar nature of $F_R$ and
$\delta I_{\mathrm m}=-\tfrac12\int_V T_{ab}u^{ab}\,dV_g$ now gives
\begin{equation}
 \delta I_f=\frac{1}{16\pi G}\int_V
 \left[F_R R_{ab}-\tfrac12 f g_{ab}
        +(g_{ab}\Box-\nabla_a\nabla_b)F_R-8\pi G T_{ab}\right]u^{ab}\,dV_g .
 \label{a:variation}
\end{equation}
Because $u^{ab}$ is arbitrary and symmetric, the bracket vanishes pointwise.
Inserting $F_R=1+2bR$ and collecting powers of $b$ gives
\begin{align}
 G_{ab}+\Lambda_0g_{ab}
 +b\left[2R R_{ab}-\tfrac12 R^2 g_{ab}
       +2(g_{ab}\Box-\nabla_a\nabla_b)R\right]
 &=8\pi G T_{ab}. \label{a:quadratic}
\end{align}
The trace follows directly in four dimensions. The two algebraic $R^2$ terms
cancel, and the derivative terms contribute $2b(4\Box-\Box)R$. Hence
\begin{equation}
 -R+4\Lambda_0+6b\Box R=8\pi G T,
 \qquad T=g^{ab}T_{ab}.
 \label{a:trace}
\end{equation}
These expressions agree with the metric field equation and its trace in
Ref.~\cite{sotiriou2010}, Sec.~II.A, Eqs.~(6) and (8). At $b=0$ the full
tensor equation reduces to $G_{ab}+\Lambda_0g_{ab}=8\pi G T_{ab}$, with an
algebraic trace. At $b\ne0$, with $\Lambda_0=0$ and vacuum stress, the
trace instead reads $(\Box-m_s^2)R=0$ with $m_s^2=1/(6b)$.
Here $m_s^2$ is positive for $b>0$ and negative for $b<0$
\cite{sotiriou2010,defelice2010}.

\subsection{A metric perturbation that carries the scalar mode}

A trace solution by itself would leave the remaining tensor components
unchecked. Take a flat vacuum background $\eta_{ab}$ and any nonzero real
solution $\chi$ of $(\Box_0-m_s^2)\chi=0$, with
$\Box_0=\eta^{ab}\partial_a\partial_b$. Choose the covariant metric
perturbation $p_{ab}=2\sigma\eta_{ab}$ with $\sigma=-b\chi$. Its linear
connection variation is
\begin{equation}
 \delta\Gamma^c{}_{ab}=\delta^c_a\partial_b\sigma
    +\delta^c_b\partial_a\sigma-\eta_{ab}\partial^c\sigma .
\end{equation}
The trace $\delta\Gamma^c{}_{ac}=4\partial_a\sigma$ and
Eq.~\eqref{a:palatini} then give
\begin{align}
 \delta R_{ab}&=-2\partial_a\partial_b\sigma-\eta_{ab}\Box_0\sigma,
 &\delta R&=-6\Box_0\sigma=6b\Box_0\chi=\chi,\label{a:liftR}\\
 \delta G_{ab}&=-2(\partial_a\partial_b-\eta_{ab}\Box_0)\sigma
     =2b(\partial_a\partial_b-\eta_{ab}\Box_0)\chi .
 \label{a:liftG}
\end{align}
At linear order, the $RR_{ab}$ and $R^2g_{ab}$ terms in Eq.~\eqref{a:quadratic}
vanish because the background is flat. The remaining derivative term is
$2b(\eta_{ab}\Box_0-\partial_a\partial_b)\delta R$, which cancels
Eq.~\eqref{a:liftG}. All linearized vacuum equations are therefore satisfied.
The Einstein vacuum trace on the same background enforces $\delta R=0$.
For $b>0$, the real part of $\exp[i(\mathbf{k}\cdot\mathbf{x}-\omega t)]$
gives a local example upon setting $\omega^2=|\mathbf{k}|^2+m_s^2$ and
multiplying by a curvature amplitude. This test compares the local field
operators and places no conditions on scattering data at infinity.

For each $f$, fix a configuration with $I_f\ne0$. The regulator exponential
$\exp(C_0+iI_f/\epsilon)$ has an essential singularity at $\epsilon=0$ for
both choices of $b$. At finite nonzero $\epsilon$, its first variation is
$(i/\epsilon)\exp(C_0+iI_f/\epsilon)\delta I_f$, and it recovers precisely
the operator in Eq.~\eqref{a:variation}. The same singularity class thus
accommodates both the Einstein trace constraint and the propagating scalar
curvature mode. A thermodynamic account of curvature-dependent field equations
would have to supply its own entropy and balance law
\cite{eling2006}. The Noether-charge construction also starts with a specified
covariant Lagrangian \cite{iyer1994}.

\subsection{Can a squared field residual supply the amplitude?}
\label{a:residual}

A proposed real amplitude could use the Einstein residual
$\mathcal E_{ab}=G_{ab}+\Lambda_0g_{ab}-8\pi G T_{ab}$ and set
\begin{equation}
 C[g]=-\gamma\int_V \mathcal E_{ab}\mathcal E^{ab}\,dV_g,\qquad \gamma>0 .
 \label{a:residualC}
\end{equation}
This prescription already selects the tensor equation through the definition
of $\mathcal E_{ab}$. It also faces two independent mathematical difficulties.
The Lorentzian contraction can vanish for a nonzero tensor. For a nonzero
null covector $k_a$, take $\mathcal E_{ab}=k_a k_b$ at a point. Then
$\mathcal E_{ab}\mathcal E^{ab}=(k_a k^a)^2=0$.

Even a nonzero value of the integral can be stationary. A metric example
exhibits the obstruction within Eq.~\eqref{a:residualC}. Prescribe
$T_{ab}=0$ and $\Lambda_0=0$, so $\mathcal E_{ab}=G_{ab}$. In four dimensions
\begin{equation}
 G_{ab}G^{ab}
   =R_{ab}R^{ab}-R^2+\tfrac14(g_{ab}g^{ab})R^2=R_{ab}R^{ab}.
 \label{a:residual4d}
\end{equation}
Consider a finite patch of a constant-curvature metric with
$R_{ab}=k g_{ab}$ and constant $k\ne0$. Here $G_{ab}=-k g_{ab}$, so the
residual is nonzero throughout and has contraction $4k^2$. A direct
variation of $R_{ab}R^{ab}=g^{ac}g^{bd}R_{ab}R_{cd}$ gives
\begin{align}
 \delta\!\int_V R_{cd}R^{cd}\,dV_g
 &=\int_V\!\left[\left(2R_a{}^cR_{bc}-\tfrac12 g_{ab}R_{cd}R^{cd}\right)u^{ab}
                +2R^{ab}\delta R_{ab}\right]dV_g\nonumber\\
 &=2k\int_V g^{ab}\delta R_{ab}\,dV_g
   =2k\int_V(\Box u-\nabla_a\nabla_bu^{ab})\,dV_g=0 .
 \label{a:residualvariation}
\end{align}
In the second line the algebraic coefficient is
$(2k^2-\tfrac12\,4k^2)g_{ab}=0$ and both divergences integrate to zero for
compactly supported perturbations. Thus this metric is a stationary point
of $C$ despite failing the prescribed Einstein vacuum equation. Positivity
of a replacement norm alone would still leave the first-variation issue.
For example, the scalar residual $e(x)=x^2-1$ has zeros at $x=\pm1$, while
$\frac{d}{dx}e(x)^2=4x(x^2-1)$ also vanishes at $x=0$, where $e=-1$.

\section{Exteriors with identical horizon data and different curvature} 
\label{s:exteriors}

Fix a vacuum target, $T_{ab}=0$ and $\Lambda=0$. To test whether selected data determine the vacuum equations, one must allow candidate geometries off shell. Consider the one-parameter family of trial exteriors used in the author's earlier analysis \cite{chen2026},
\begin{align}
 ds^2&=-F_\eta(r)\,dt^2+F_\eta(r)^{-1}dr^2+r^2d\Omega^2,\qquad
 d\Omega^2=d\theta^2+\sin^2\theta\,d\phi^2,\nonumber\\
 F_\eta(r)&=1-\frac{r_h}{r}+\eta\frac{r_h^2(r-r_h)^2}{r^4},
 \qquad r_h>0,\quad \eta\geq 0. \label{s:metric}
\end{align}
Here $r$ is areal radius and the static Killing field $\chi=\partial_t$ has unit norm in magnitude at infinity. We compare metrics with the same $r_h$. The Schwarzschild member has $\eta=0$. For $r>r_h$, the first two terms in $F_\eta$ have positive sum and the deformation is nonnegative, so there is no further exterior zero. Exterior matter can in general change the relation between area and surface gravity in static spherical geometries \cite{visser1992}. The double zero of this particular deformation at $r_h$ makes the first horizon derivative independent of $\eta$.

\subsection{Area, residue, surface gravity, and mass}

Write $z=r-r_h$. Expanding $z/(r_h+z)$ and $\eta r_h^2z^2/(r_h+z)^4$ separately gives
\begin{align}
 F_\eta(r_h+z)&=\frac{z}{r_h}+(\eta-1)\frac{z^2}{r_h^2}
 +O\big((z/r_h)^3\big),\nonumber\\
 \frac{1}{F_\eta(r_h+z)}&=\frac{r_h}{z}+(1-\eta)+O(z/r_h).
 \label{s:germ}
\end{align}
Thus $F_\eta'(r_h)=1/r_h$. In ingoing coordinates $dv=dt+dr/F_\eta$ the radial metric is $-F_\eta dv^2+2\,dv\,dr$. On the future Killing horizon $\chi=\partial_v$, $\chi_a dx^a=dr$, and $d(\chi^2)=-F_\eta'(r_h)dr$. The horizon relation $\nabla_a(\chi^2)=-2\kappa\chi_a$, the induced round metric, and the coefficient of $dz/z$ in Eq.~\eqref{s:germ} give, respectively,
\begin{equation}
 \kappa=\frac{1}{2r_h},\qquad
 A_H=\int r_h^2\sin\theta\,d\theta\,d\phi=4\pi r_h^2,\qquad
 R_H=\mathop{\rm Res}_{z=0}\frac{dr}{F_\eta}=r_h=\frac{1}{2\kappa}.
 \label{s:data}
\end{equation}
$R_H$ is the residue of the radial one-form in this time normalization. It is invariant under a locally invertible holomorphic change of radial coordinate when the one-form is transformed with its differential.

The ADM surface integral gives a separate check at the other end of the exterior. On a $t=\mathrm{const.}$ slice in asymptotically Cartesian coordinates, put $n_i=x_i/r$ and $u=F_\eta^{-1}-1$. The spatial metric perturbation about the Euclidean metric is $h_{ij}=u n_i n_j$. Since $\partial_j n_i=(\delta_{ij}-n_i n_j)/r$,
\begin{align}
 \partial_j h_{ij}&=(u'+2u/r)n_i,\qquad
 \partial_i h_{jj}=u'n_i,\nonumber\\
 M_{\mathrm{ADM}}&=\frac{1}{16\pi G}\lim_{r\to\infty}
 \int_{S_r}(\partial_jh_{ij}-\partial_i h_{jj})n_i\,dA
 =\lim_{r\to\infty}\frac{ru}{2G}=\frac{r_h}{2G}. \label{s:mass}
\end{align}
In the last step $F_\eta=1-r_h/r+O(r^{-2})$, hence $u=r_h/r+O(r^{-2})$. For comparison, the geometric spherical mass $m(r)=r[1-g^{ab}(\partial_a r)(\partial_b r)]/(2G)=r(1-F_\eta)/(2G)$ has the same limit \cite{misner1964,hayward1996}. No vacuum field equation enters this calculation.

For a simple outer zero $F=2\kappa z+O(z^2)$ with $\kappa>0$, Wick rotation $t=-i\tau$ gives $F\,d\tau^2+dz^2/F$ in the radial plane. Set $z=\kappa\rho^2/2$, so $dz=\kappa\rho\,d\rho$ and the leading terms become $d\rho^2+\kappa^2\rho^2d\tau^2$. Regularity at the origin fixes the angular period of $\kappa\tau$ to $2\pi$. The inverse period with respect to the normalized time at infinity therefore gives
\begin{equation}
 \beta_H=\frac{2\pi}{\kappa},\qquad T_H=\frac{\kappa}{2\pi}
 =\frac{1}{4\pi r_h}.
 \label{s:temperature}
\end{equation}
This Euclidean period also appears in the relation between thermal Green functions and horizon regularity \cite{hartle1976,gibbons1977}. A topological calculation on the Euclidean radial two-manifold is another route to temperature under its geometric hypotheses \cite{robson2019}. Hawking's radiation calculation supplies the distinct quantum-field interpretation \cite{hawking1975}.

\subsection{A bulk tensor component that distinguishes the exteriors}

\begin{figure}[htbp]
\centering
\includegraphics[width=\linewidth]{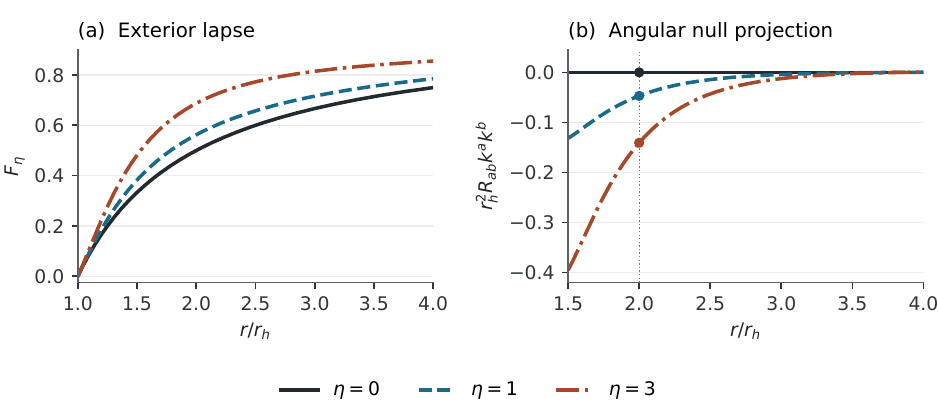}
\caption{Trial geometries in areal radius. (a) All three lapse functions vanish at \(r_h\) with the same slope. (b) The Ricci contraction along \(k^{\hat a}=(1,0,1,0)\) separates the exteriors. The dots mark \(r=2r_h\), where the dimensionless projection takes the exact value \(-3\eta/64\).}
\label{fig:deform}
\end{figure}

For a general $F$ in Eq.~\eqref{s:metric}, primes denote $d/dr$. Substitution in the Levi--Civita formula
$\Gamma^a{}_{bc}=g^{ad}(\partial_b g_{cd}+\partial_c g_{bd}-\partial_d g_{bc})/2$
gives the following nonzero coefficients, up to lower-index symmetry.
\begin{align}
 \Gamma^t{}_{tr}&=\frac{F'}{2F},&
 \Gamma^r{}_{tt}&=\frac{FF'}2,&
 \Gamma^r{}_{rr}&=-\frac{F'}{2F}, \nonumber\\
 \Gamma^r{}_{\theta\theta}&=-rF,&
 \Gamma^r{}_{\phi\phi}&=-rF\sin^2\theta,&
 \Gamma^\theta{}_{r\theta}&=\Gamma^\phi{}_{r\phi}=\frac1r, \nonumber\\
 \Gamma^\theta{}_{\phi\phi}&=-\sin\theta\cos\theta,&
 \Gamma^\phi{}_{\theta\phi}&=\cot\theta.&& \label{s:connection}
\end{align}
In particular $\Gamma^c{}_{cr}=2/r$ and $\Gamma^c{}_{c\theta}=\cot\theta$. Inserting these in
$R_{ab}=\partial_c\Gamma^c{}_{ab}-\partial_b\Gamma^c{}_{ac}
+\Gamma^c{}_{cd}\Gamma^d{}_{ab}-\Gamma^c{}_{bd}\Gamma^d{}_{ac}$
yields
\begin{align}
 R_{tt}&=(FF'/2)' +FF'/r-F'^2/2
 =F(F''/2+F'/r),\nonumber\\
 R_{rr}&=(-F'/2F)' +2/r^2-F'/(rF)-F'^2/(2F^2)-2/r^2
 =-(F''/2+F'/r)/F,\nonumber\\
 R_{\theta\theta}&=(-rF)'+\csc^2\theta-2F+2F-\cot^2\theta
 =1-F-rF',\qquad R_{\phi\phi}=\sin^2\theta\,R_{\theta\theta}.
 \label{s:ricci}
\end{align}
The contraction $R=-R_{tt}/F+F R_{rr}+2R_{\theta\theta}/r^2$ gives
$R=-F''-4F'/r+2(1-F)/r^2$. Taking $G^a{}_b=R^a{}_b-R\delta^a_b/2$ then gives
\begin{equation}
 G^t{}_t=G^r{}_r=\frac{rF'+F-1}{r^2},\qquad
 G^\theta{}_\theta=G^\phi{}_\phi=\frac{F''}{2}+\frac{F'}r .
 \label{s:einstein}
\end{equation}
Both expressions vanish for $F_0$. To see what the deformation adds, expand
$F_\eta-F_0=\eta r_h^2(r^{-2}-2r_h r^{-3}+r_h^2r^{-4})$.
A monomial $cr^{-p}$ contributes $(1-p)cr^{-p-2}$ to the first component and $p(p-1)cr^{-p-2}/2$ to the second. Applying these identities at $p=2,3,4$ gives
\begin{align}
 G^t{}_t&=\eta r_h^2\frac{-r^2+4r_hr-3r_h^2}{r^6},\nonumber\\
 G^\theta{}_\theta&=\eta r_h^2\frac{r^2-6r_hr+6r_h^2}{r^6}. \label{s:residual}
\end{align}
At $r=2r_h$, the numerators in parentheses reduce to $r_h^2$ and $-2r_h^2$. Consequently,
\begin{equation}
 G^t{}_t(2r_h)=\frac{\eta}{64r_h^2},\qquad
 G^\theta{}_\theta(2r_h)=-\frac{\eta}{32r_h^2}. \label{s:testpoint}
\end{equation}
In the static orthonormal frame, the future null vector $k^{\hat a}=(1,0,1,0)$ tests their difference. Its zero norm removes the trace term in $G_{ab}k^ak^b$, leaving
\begin{equation}
 R_{ab}k^ak^b=-G^t{}_t+G^\theta{}_\theta
 =-\frac{3\eta}{64r_h^2}\qquad (r=2r_h).
 \label{s:angularnull}
\end{equation}
Figure~\ref{fig:deform} shows this projection across the exterior. The radial null direction $(1,1,0,0)$ gives zero because $G^t{}_t=G^r{}_r$ throughout the exterior. Testing only that direction would miss every deformed member. The assignment $T_{ab}=G_{ab}/(8\pi G)$ would pose a different matter problem. In fact, the resulting effective source for $\eta>0$ would violate the null energy condition in the angular null direction at the test point. The counterexample concerns off-shell tests of the specified vacuum equation.

Now take $C_H$ to be any fixed dimensionless function of the common endpoint data in specified units, and fix real $\nu\ne0$. In the same areal coordinate $z$, the data determine the whole series
\begin{equation}
 Z_H(z)=\exp\left(C_H+\frac{i\nu R_H}{z}\right)
 =e^{C_H}\sum_{j=0}^{\infty}\frac{(i\nu r_h)^j}{j!\,z^j}. \label{s:ansatz}
\end{equation}
Every Laurent coefficient agrees at $\eta=0$ and $\eta>0$. Yet Eq.~\eqref{s:testpoint} separates the vacuum member from all the others. A criterion based exclusively on this $Z_H$, or on the endpoint data themselves, therefore cannot be equivalent to the bulk vacuum equations on the trial class. There is a converse within this specified one-parameter ansatz. The constant coefficient $c_0$ of $1/F_\eta$ in the areal coordinate satisfies $c_0=1-\eta$ by Eq.~\eqref{s:germ}, so that $\eta=1-c_0$. One regular coefficient therefore determines the entire trial metric once $r_h$ and the family are given. Unlike the residue of the one-form, this coefficient depends on the radial coordinate.

\section{The wave phase at simple and double horizons}
\label{s:waves}

A physical phase with a singular radial dependence occurs even for a test field on a prescribed geometry. For a minimally coupled massless scalar, insert $a\exp(i\Theta/\delta)$ in $\Box\Phi=0$, with $\delta$ a formal short-wavelength parameter unrelated to the entropy regulator. After division by $\exp(i\Theta/\delta)$, the equation reads
\begin{equation}
 0=\Box a + \frac{i}{\delta}
 (2\nabla^b a\,\nabla_b\Theta+a\Box\Theta)
 -\frac{a}{\delta^2}g^{ab}\partial_a\Theta\partial_b\Theta .
 \label{s:wkb}
\end{equation}
The leading coefficient where $a\ne0$ gives the null Hamilton--Jacobi equation. Absorb the phase scale into the frequency and write the radial eikonal as $\Theta=-\omega t+W(r)$ with $\omega>0$. Since $g^{tt}=-1/F$ and $g^{rr}=F$,
\begin{equation}
 -\frac{\omega^2}{F}+F(W')^2=0,\qquad
 W'=\pm\frac{\omega}{F},\qquad
 e^{i\Theta_{\rm out}}=e^{-i\omega t}e^{i\omega r_*},
 \qquad dr_*=\frac{dr}{F}.
 \label{s:tortoise}
\end{equation}
The outgoing sign follows from constant $t-r_*$ on an outgoing radial ray. Near-horizon continuations of this equation enter the Hamilton--Jacobi approach to tunnelling \cite{srinivasan1999,vanzo2011}. Treating backreaction in a tunnelling calculation requires further input \cite{parikh2000}.

\subsection{A simple zero produces a logarithmic branch}

For analytic $F=2\kappa z+O(z^2)$, subtract $1/(2\kappa z)$ from $1/F$ to obtain a holomorphic function $b(z)$. Choose a local primitive $h'=b$ and a length $\ell>0$. On a chosen branch,
\begin{align}
 r_*&=\frac{1}{2\kappa}\log(z/\ell)+h(z),\nonumber\\
 e^{i\omega r_*}&=(z/\ell)^{i\omega/(2\kappa)} e^{i\omega h(z)}.
 \label{s:simple}
\end{align}
A positive circuit about zero adds $2\pi i$ to the logarithm, so the outgoing radial factor acquires $\exp[-\pi\omega/\kappa]$. This statement fixes the static coordinate $t$ during continuation. For example, at fixed ingoing time $v=t+r_*$ the same full outgoing mode is $e^{-i\omega v}e^{2i\omega r_*}$, with a different radial factor. The static radial monodromy alone thus gives no normalized emission probability. Hawking's choice of mode propagation and the distinction among quantum states enter the radiation calculation \cite{hawking1975,unruh1976}. Equilibrium statements for a regular state on a bifurcate Killing horizon require additional hypotheses \cite{kaywald1991}, and exterior transmission coefficients enter the flux at infinity \cite{page1976}. Monodromy methods applied to a full radial wave equation extract spectral or scattering information by matching across several singular points or imposing global boundary conditions \cite{motl2003,castro2013}.

\subsection{Coalescing zeros and the extremal radial factor}

Exact tortoise coordinates for the nonextremal and extremal charged metrics also appear in analyses of black-hole formation and stress tensors \cite{liberati2000,balbinot2007}. The charged Reissner--Nordstr\"om family exhibits both analytic structures within one metric ansatz. Take $F=(r-r_+)(r-r_-)/r^2$ with $r_+>r_->0$. Writing $r^2=(r-r_+)(r-r_-)+A_+(r-r_-)+A_-(r-r_+)$ and evaluating at each root fixes both coefficients.
\begin{align}
 \frac{1}{F}&=1+\frac{A_+}{r-r_+}+\frac{A_-}{r-r_-},\qquad
 A_+=\frac{r_+^2}{r_+-r_-},\quad
 A_-=-\frac{r_-^2}{r_+-r_-}, \nonumber\\
 r_*&=r+A_+\log((r-r_+)/\ell)+A_-\log((r-r_-)/\ell)
 +\mathrm{const.} \label{s:twopoles}
\end{align}
The outer-horizon slope $F'(r_+)=(r_+-r_-)/r_+^2$ gives $\kappa_+=1/(2A_+)$.
As $r_\pm\to r_h>0$, $A_+$ and $A_-$ diverge with opposite signs while $A_++A_-=r_++r_-\to2r_h$. A contour enclosing both poles has this finite total residue. A contour enclosing only the outer pole measures $A_+$. These limits concern different contours.

The primitive itself has a regular coalescence limit at any fixed exterior radius. To see how the inverse power emerges, set $r_\pm=r_h\pm d$ and hold $z=r-r_h>0$ fixed while $d\downarrow0$. For $u(x)=x^2\log((r-x)/\ell)$ the sum of logarithms in Eq.~\eqref{s:twopoles} equals the symmetric difference quotient
\begin{equation}
 \frac{u(r_h+d)-u(r_h-d)}{2d}
 \longrightarrow u'(r_h)=2r_h\log(z/\ell)-\frac{r_h^2}{z}.
 \label{s:fixedradius}
\end{equation}
The expansion is local in $d/z$ and therefore cannot be applied while approaching the outer horizon at fixed $d$.

At exact degeneracy $z=r-r_h$ and $F=z^2/(z+r_h)^2$. Expanding the numerator and integrating each term gives
\begin{align}
 \frac1F &= 1+\frac{2r_h}{z}+\frac{r_h^2}{z^2},\qquad
 r_*= z+2r_h\log(z/\ell)-\frac{r_h^2}{z}+\mathrm{const.},\nonumber\\
 e^{i\omega r_*}&=e^{i\omega\,\mathrm{const.}}e^{i\omega z}
 (z/\ell)^{2i\omega r_h}\exp(-i\omega r_h^2/z). \label{s:double}
\end{align}
Differentiating $r_*$ returns $1/F$, fixing the sign of the inverse-power term. For $\omega r_h\ne0$ the last factor has an isolated essential singularity. The full radial mode also contains the multivalued power and consequently requires a branch. The frequency and the coefficient $r_h^2$ are fixed by the probe and the prescribed geometry.

In this family $\kappa_+/(2\pi)\to0$ along the nonextremal outer horizons. In the exact extremal Euclidean geometry the radial proper distance to $z=0$ diverges as $\int_0 (r_h+z)dz/z$, so the regular-origin argument leading to Eq.~\eqref{s:temperature} no longer determines a Euclidean period \cite{angheben2005,hawkinghorowitz1995}. The distinct extremal limit of the inter-horizon region gives another geometric expression of this discontinuity \cite{carroll2009}. In collapse models, state-dependent transients can also affect the behavior of the stress tensor near an extremal horizon \cite{liberati2000,balbinot2007}. In particular, inserting the finite merged residue $2r_h$ in the simple-zero formula would give a spurious nonzero temperature. The wave calculation identifies the origin of the essential factor without imposing any bulk field equation on the metric.

\section{Discussion and conclusions}
\label{sec:discussion}
Three operations on the exponential answer different physical questions. Field variation at finite regulator tests the stationary configurations of the chosen phase and amplitude. A regulator contour at fixed fields extracts a Laurent coefficient. Continuation in the physical radius at fixed geometry tests how a wave or a radial differential behaves near a horizon. Table~\ref{tab:tests} gives the decisive quantity in each case.

\begin{table}[htbp]
\centering\small
\caption{Information determined by different operations, with the input held fixed as indicated.}
\label{tab:tests}
\renewcommand{\arraystretch}{1.16}
\begin{tabular}{@{}>{\raggedright\arraybackslash}p{0.27\linewidth}>{\raggedright\arraybackslash}p{0.32\linewidth}>{\raggedright\arraybackslash}p{0.33\linewidth}@{}}
\toprule
Input & Operation & Consequence \\
\midrule
Real \(C,K=A/B\) on field space & Set \(\delta e^{C+iK}=0\) in every admissible direction & Both first variations vanish. The modulus alone retains only \(C\).\\
Null-vector phase, fixed \(C_0,\epsilon\) & Vary \(n^a,\lambda\), then probe every null direction & Curvature commutator and stress conservation give Eq.~\eqref{n:Einstein}.\\
The same phase at fixed fields & Integrate \(Z_\epsilon\,d\epsilon\) on a circle & The normalized residue is precisely \(S_\lambda\), including when it vanishes.\\
Metric phase \(I_f\ne0\) & Classify the regulator singularity for two actions & Both are essential. Only the quadratic action supports the scalar mode in Eq.~\eqref{a:liftR} around flat vacuum.\\
Horizon data of \(F_\eta\) & Hold \(A_H,\kappa,R_H,M_{\rm ADM}\) fixed & The exterior angular null curvature can vary. The regular coefficient \(1-\eta\) resolves this one-parameter ambiguity in areal radius.\\
Charged test-wave background & Merge the two simple horizon poles & The radial phase contains an essential exponential times a multivalued power, Eq.~\eqref{s:double}.\\
\bottomrule
\end{tabular}
\end{table}

A statistical interpretation requires a separate physical construction. For a trace-class canonical ensemble with a temperature-independent Hamiltonian \(H\), the canonical trace \(Z_{\rm can}=\operatorname{Tr}e^{-\beta H}\) obeys \(-\partial_\beta\log Z_{\rm can}=\langle H\rangle_\beta\) wherever the energy trace converges and differentiation under the trace is valid. Inserting \(\rho=e^{-\beta H}/Z_{\rm can}\) into \(-\operatorname{Tr}(\rho\log\rho)\) gives \(S_{\rm can}=\log Z_{\rm can}+\beta\langle H\rangle_\beta\). Our ansatz specifies no density matrix. Euclidean black-hole thermodynamics fixes an action and boundary conditions \cite{gibbons1977}. Likewise, identifying a horizon integral with entropy in a theory with a specified Lagrangian requires the corresponding Noether charge in the Wald construction \cite{wald1993,iyer1994}. Its behavior under changes of stationary horizon cross-section and the appearance of intrinsic curvature in higher-curvature entropy demonstrate the dependence on geometric and dynamical input \cite{jkm1994,jacobsonmyers1993}. Bulk--surface identities for curvature actions provide another example where the tensor structure is specified before the boundary term can be interpreted \cite{mukhopadhyay2006}.

The scope of the obstruction is fixed by its counterexample. Any deterministic operation applied only to the shared endpoint data gives the same answer for all \(\eta\). Equation~\eqref{s:angularnull} gives different curvature values at the same areal radius. Supplying a further regular coefficient resolves this ambiguity within the stated family. Prescribing the entire analytic metric in a patch would give still more information. The all-null functional tests an angular direction missed by radial probes and thereby detects the deformed exterior. A proposal for independent gravitational dynamics must specify what supplies this additional information and exhibit an equation or a prediction that can distinguish geometries with the same input horizon data.

\paragraph{Reproducibility.}
The supplementary code differentiates the spherical metric in all coordinates and checks all sixteen mixed Einstein components, with Schwarzschild and de Sitter as benchmarks. An exact rank calculation recovers the one-dimensional kernel of the null-projection constraints. A separate Cartesian linearization checks all sixteen components for the quadratic-gravity scalar perturbation. Direct contour quadrature at two radii and two working precisions checks the residue against the Laurent-coefficient sum for two choices of regular amplitude. The supplementary results specify the parameters, tolerances and software versions. These computations test the explicit examples. The general implications follow from the derivations above.

\section*{Declaration of AI use}
AI tools assisted with checking formulas, preparing symbolic and numerical verification scripts, and typesetting the manuscript in \LaTeX. They also assisted with English-language editing and the organization of bibliographic checks. The derivations and the accompanying scripts document how the mathematical results were checked.

\bibliographystyle{unsrtnat}
\bibliography{references}

@article{jacobson1995,
  author = {Jacobson, Ted},
  title = {{Thermodynamics of Spacetime: The Einstein Equation of State}},
  journal = {Phys. Rev. Lett.},
  year = {1995},
  volume = {75},
  pages = {1260},
  doi = {10.1103/PhysRevLett.75.1260}
}

@article{eling2006,
  author = {Eling, Christopher and Guedens, Raf and Jacobson, Ted},
  title = {{Nonequilibrium Thermodynamics of Spacetime}},
  journal = {Phys. Rev. Lett.},
  year = {2006},
  volume = {96},
  pages = {121301},
  doi = {10.1103/PhysRevLett.96.121301}
}

@article{guedens2012,
  author = {Guedens, Raf and Jacobson, Ted and Sarkar, Sudipta},
  title = {{Horizon entropy and higher curvature equations of state}},
  journal = {Phys. Rev. D},
  year = {2012},
  volume = {85},
  pages = {064017},
  doi = {10.1103/PhysRevD.85.064017}
}

@article{dey2016,
  author = {Dey, Ramit and Liberati, Stefano and Mohd, Arif},
  title = {{Higher derivative gravity: Field equation as the equation of state}},
  journal = {Phys. Rev. D},
  year = {2016},
  volume = {94},
  pages = {044013},
  doi = {10.1103/PhysRevD.94.044013}
}

@article{jacobson2016,
  author = {Jacobson, Ted},
  title = {{Entanglement Equilibrium and the Einstein Equation}},
  journal = {Phys. Rev. Lett.},
  year = {2016},
  volume = {116},
  pages = {201101},
  doi = {10.1103/PhysRevLett.116.201101}
}

@article{bueno2017,
  author = {Bueno, Pablo and Min, Vincent S. and Speranza, Antony J. and Visser, Manus R.},
  title = {{Entanglement equilibrium for higher order gravity}},
  journal = {Phys. Rev. D},
  year = {2017},
  volume = {95},
  pages = {046003},
  doi = {10.1103/PhysRevD.95.046003}
}

@article{padmanabhan2007null,
  author = {Padmanabhan, T. and Paranjape, Aseem},
  title = {{Entropy of null surfaces and dynamics of spacetime}},
  journal = {Phys. Rev. D},
  year = {2007},
  volume = {75},
  pages = {064004},
  doi = {10.1103/PhysRevD.75.064004}
}

@article{lovelock1971,
  author = {Lovelock, David},
  title = {{The Einstein Tensor and Its Generalizations}},
  journal = {J. Math. Phys.},
  year = {1971},
  volume = {12},
  pages = {498--501},
  doi = {10.1063/1.1665613}
}

@article{padmanabhan2010,
  author = {Padmanabhan, T.},
  title = {{Thermodynamical aspects of gravity: new insights}},
  journal = {Rep. Prog. Phys.},
  year = {2010},
  volume = {73},
  pages = {046901},
  doi = {10.1088/0034-4885/73/4/046901}
}

@article{padmanabhan2002,
  author = {Padmanabhan, T.},
  title = {{Classical and quantum thermodynamics of horizons in spherically symmetric spacetimes}},
  journal = {Class. Quantum Grav.},
  year = {2002},
  volume = {19},
  pages = {5387},
  doi = {10.1088/0264-9381/19/21/306}
}

@article{paranjape2006,
  author = {Paranjape, Aseem and Sarkar, Sudipta and Padmanabhan, T.},
  title = {{Thermodynamic route to field equations in Lanczos-Lovelock gravity}},
  journal = {Phys. Rev. D},
  year = {2006},
  volume = {74},
  pages = {104015},
  doi = {10.1103/PhysRevD.74.104015}
}

@article{mukhopadhyay2006,
  author = {Mukhopadhyay, Ayan and Padmanabhan, T.},
  title = {{Holography of gravitational action functionals}},
  journal = {Phys. Rev. D},
  year = {2006},
  volume = {74},
  pages = {124023},
  doi = {10.1103/PhysRevD.74.124023}
}

@article{wald1993,
  author = {Wald, Robert M.},
  title = {{Black hole entropy is the Noether charge}},
  journal = {Phys. Rev. D},
  year = {1993},
  volume = {48},
  pages = {R3427},
  doi = {10.1103/PhysRevD.48.R3427}
}

@article{iyer1994,
  author = {Iyer, Vivek and Wald, Robert M.},
  title = {{Some properties of the Noether charge and a proposal for dynamical black hole entropy}},
  journal = {Phys. Rev. D},
  year = {1994},
  volume = {50},
  pages = {846},
  doi = {10.1103/PhysRevD.50.846}
}

@article{jacobsonmyers1993,
  author = {Jacobson, Ted and Myers, Robert C.},
  title = {{Black hole entropy and higher curvature interactions}},
  journal = {Phys. Rev. Lett.},
  year = {1993},
  volume = {70},
  pages = {3684--3687},
  doi = {10.1103/PhysRevLett.70.3684}
}

@article{jkm1994,
  author = {Jacobson, Ted and Kang, Gungwon and Myers, Robert C.},
  title = {{On black hole entropy}},
  journal = {Phys. Rev. D},
  year = {1994},
  volume = {49},
  pages = {6587--6598},
  doi = {10.1103/PhysRevD.49.6587}
}

@article{dyer2009,
  author = {Dyer, Ethan and Hinterbichler, Kurt},
  title = {{Boundary terms, variational principles, and higher derivative modified gravity}},
  journal = {Phys. Rev. D},
  year = {2009},
  volume = {79},
  pages = {024028},
  doi = {10.1103/PhysRevD.79.024028}
}

@article{sotiriou2010,
  author = {Sotiriou, Thomas P. and Faraoni, Valerio},
  title = {{$f(R)$ theories of gravity}},
  journal = {Rev. Mod. Phys.},
  year = {2010},
  volume = {82},
  pages = {451},
  doi = {10.1103/RevModPhys.82.451}
}

@article{defelice2010,
  author = {De Felice, Antonio and Tsujikawa, Shinji},
  title = {{$f(R)$ Theories}},
  journal = {Living Rev. Relativ.},
  year = {2010},
  volume = {13},
  pages = {3},
  doi = {10.12942/lrr-2010-3}
}

@article{bekenstein1973,
  author = {Bekenstein, Jacob D.},
  title = {{Black Holes and Entropy}},
  journal = {Phys. Rev. D},
  year = {1973},
  volume = {7},
  pages = {2333},
  doi = {10.1103/PhysRevD.7.2333}
}

@article{bardeen1973,
  author = {Bardeen, J. M. and Carter, B. and Hawking, S. W.},
  title = {{The four laws of black hole mechanics}},
  journal = {Commun. Math. Phys.},
  year = {1973},
  volume = {31},
  pages = {161--170},
  doi = {10.1007/BF01645742}
}

@article{wald2001,
  author = {Wald, Robert M.},
  title = {{The Thermodynamics of Black Holes}},
  journal = {Living Rev. Relativ.},
  year = {2001},
  volume = {4},
  pages = {6},
  doi = {10.12942/lrr-2001-6}
}

@article{hawking1975,
  author = {S. W. Hawking},
  title = {{Particle creation by black holes}},
  journal = {Commun. Math. Phys.},
  volume = {43},
  pages = {199--220},
  year = {1975},
  doi = {10.1007/BF02345020}
}

@article{gibbons1977,
  author = {G. W. Gibbons and S. W. Hawking},
  title = {{Action integrals and partition functions in quantum gravity}},
  journal = {Phys. Rev. D},
  volume = {15},
  pages = {2752--2756},
  year = {1977},
  doi = {10.1103/PhysRevD.15.2752}
}

@article{visser1992,
  author = {M. Visser},
  title = {{Dirty black holes: Thermodynamics and horizon structure}},
  journal = {Phys. Rev. D},
  volume = {46},
  pages = {2445},
  year = {1992},
  doi = {10.1103/PhysRevD.46.2445}
}

@article{parikh2000,
  author = {M. K. Parikh and F. Wilczek},
  title = {{Hawking radiation as tunneling}},
  journal = {Phys. Rev. Lett.},
  volume = {85},
  pages = {5042},
  year = {2000},
  doi = {10.1103/PhysRevLett.85.5042}
}

@article{srinivasan1999,
  author = {K. Srinivasan and T. Padmanabhan},
  title = {{Particle production and complex path analysis}},
  journal = {Phys. Rev. D},
  volume = {60},
  pages = {024007},
  year = {1999},
  doi = {10.1103/PhysRevD.60.024007}
}

@article{angheben2005,
  author = {M. Angheben and M. Nadalini and L. Vanzo and S. Zerbini},
  title = {{Hawking radiation as tunneling for extremal and rotating black holes}},
  journal = {J. High Energy Phys.},
  volume = {05},
  pages = {014},
  year = {2005},
  doi = {10.1088/1126-6708/2005/05/014}
}

@article{vanzo2011,
  author = {L. Vanzo and G. Acquaviva and R. {Di Criscienzo}},
  title = {{Tunnelling methods and Hawking's radiation: Achievements and prospects}},
  journal = {Class. Quantum Grav.},
  volume = {28},
  pages = {183001},
  year = {2011},
  doi = {10.1088/0264-9381/28/18/183001}
}

@article{hartle1976,
  author = {J. B. Hartle and S. W. Hawking},
  title = {{Path-integral derivation of black-hole radiance}},
  journal = {Phys. Rev. D},
  volume = {13},
  pages = {2188},
  year = {1976},
  doi = {10.1103/PhysRevD.13.2188}
}

@article{unruh1976,
  author = {W. G. Unruh},
  title = {{Notes on black-hole evaporation}},
  journal = {Phys. Rev. D},
  volume = {14},
  pages = {870},
  year = {1976},
  doi = {10.1103/PhysRevD.14.870}
}

@article{page1976,
  author = {D. N. Page},
  title = {{Particle emission rates from a black hole: Massless particles from an uncharged, nonrotating hole}},
  journal = {Phys. Rev. D},
  volume = {13},
  pages = {198},
  year = {1976},
  doi = {10.1103/PhysRevD.13.198}
}

@article{kaywald1991,
  author = {B. S. Kay and R. M. Wald},
  title = {{Theorems on the uniqueness and thermal properties of stationary, nonsingular, quasifree states on spacetimes with a bifurcate Killing horizon}},
  journal = {Phys. Rep.},
  volume = {207},
  pages = {49--136},
  year = {1991},
  doi = {10.1016/0370-1573(91)90015-E}
}

@article{hawkinghorowitz1995,
  author = {S. W. Hawking and G. T. Horowitz and S. F. Ross},
  title = {{Entropy, area, and black hole pairs}},
  journal = {Phys. Rev. D},
  volume = {51},
  pages = {4302--4314},
  year = {1995},
  doi = {10.1103/PhysRevD.51.4302}
}

@article{carroll2009,
  author = {S. M. Carroll and M. C. Johnson and L. Randall},
  title = {{Extremal limits and black hole entropy}},
  journal = {J. High Energy Phys.},
  volume = {11},
  pages = {109},
  year = {2009},
  doi = {10.1088/1126-6708/2009/11/109}
}

@article{liberati2000,
  author = {S. Liberati and T. Rothman and S. Sonego},
  title = {{Nonthermal nature of incipient extremal black holes}},
  journal = {Phys. Rev. D},
  volume = {62},
  pages = {024005},
  year = {2000},
  doi = {10.1103/PhysRevD.62.024005}
}

@article{balbinot2007,
  author = {R. Balbinot and A. Fabbri and S. Farese and R. Parentani},
  title = {{Hawking radiation from extremal and nonextremal black holes}},
  journal = {Phys. Rev. D},
  volume = {76},
  pages = {124010},
  year = {2007},
  doi = {10.1103/PhysRevD.76.124010}
}

@article{misner1964,
  author = {C. W. Misner and D. H. Sharp},
  title = {{Relativistic equations for adiabatic, spherically symmetric gravitational collapse}},
  journal = {Phys. Rev.},
  volume = {136},
  pages = {B571},
  year = {1964},
  doi = {10.1103/PhysRev.136.B571}
}

@article{hayward1996,
  author = {S. A. Hayward},
  title = {{Gravitational energy in spherical symmetry}},
  journal = {Phys. Rev. D},
  volume = {53},
  pages = {1938},
  year = {1996},
  doi = {10.1103/PhysRevD.53.1938}
}

@article{robson2019,
  author = {C. W. Robson and L. {Di Mauro Villari} and F. Biancalana},
  title = {{Topological nature of the Hawking temperature of black holes}},
  journal = {Phys. Rev. D},
  volume = {99},
  pages = {044042},
  year = {2019},
  doi = {10.1103/PhysRevD.99.044042}
}

@article{motl2003,
  author = {L. Motl and A. Neitzke},
  title = {{Asymptotic black hole quasinormal frequencies}},
  journal = {Adv. Theor. Math. Phys.},
  volume = {7},
  pages = {307},
  year = {2003},
  doi = {10.4310/ATMP.2003.v7.n2.a4}
}

@article{castro2013,
  author = {A. Castro and J. M. Lapan and A. Maloney and M. J. Rodriguez},
  title = {{Black hole monodromy and conformal field theory}},
  journal = {Phys. Rev. D},
  volume = {88},
  pages = {044003},
  year = {2013},
  doi = {10.1103/PhysRevD.88.044003}
}

@misc{chen2026,
  author = {Chen, Wen-Xiang},
  title = {Geometry as Thermodynamics: Entropy Stationarity and Horizon Residues},
  year = {2026},
  note = {Preprint, arXiv:2609.30660v1 [gr-qc]},
  url = {https://arxiv.org/abs/2609.30660v1}
}

@book{conway1978,
  author = {Conway, John B.},
  title = {Functions of One Complex Variable {I}},
  edition = {2nd},
  series = {Graduate Texts in Mathematics},
  volume = {11},
  publisher = {Springer},
  address = {New York},
  year = {1978},
  doi = {10.1007/978-1-4612-6313-5}
}

@book{stein2003,
  author = {Stein, Elias M. and Shakarchi, Rami},
  title = {Complex Analysis},
  series = {Princeton Lectures in Analysis},
  volume = {2},
  publisher = {Princeton University Press},
  address = {Princeton},
  year = {2003},
  isbn = {9780691113852}
}

@article{olver1974,
  author = {Olver, F. W. J.},
  title = {Error Bounds for Stationary Phase Approximations},
  journal = {SIAM Journal on Mathematical Analysis},
  volume = {5},
  number = {1},
  pages = {19--29},
  year = {1974},
  doi = {10.1137/0505003}
}
\end{document}